\documentclass[11pt,a4paper]{article}

\normalfont\upshape

\usepackage[T1]{fontenc}
\usepackage[utf8]{inputenc}
\usepackage[english]{babel}
\usepackage{natbib}
\usepackage[margin=2.5cm]{geometry}

\usepackage{setspace}

\usepackage{amsmath, amssymb, amsfonts, amsthm, mathtools}
\usepackage{dutchcal}

\DeclareFontFamily{U}{BOONDOX-calo}{}
\DeclareFontShape{U}{BOONDOX-calo}{m}{n}{<-> BOONDOX-r-calo}{}
\DeclareFontShape{U}{BOONDOX-calo}{b}{n}{<-> BOONDOX-b-calo}{}

\AtBeginDocument{
  \DeclareMathAlphabet{\mycalli}{U}{BOONDOX-calo}{m}{n}
  \SetMathAlphabet{\mycalli}{bold}{U}{BOONDOX-calo}{b}{n}
}

\DeclareMathAlphabet{\mycallib}{U}{BOONDOX-calo}{b}{n}
\usepackage{algorithm, algpseudocode}
\usepackage{graphicx}
\usepackage{booktabs}
\usepackage{array}
\usepackage{xcolor}

\usepackage[hidelinks]{hyperref}

\theoremstyle{definition}
\usepackage{amsthm}
\newtheorem{proposition}{Proposition}
\numberwithin{equation}{section}

\begin{document}

\title{A nonparametric latent block model for  co-clustering}
\author{Raul Zanatta$^{1,*}$ \qquad Giovanna Menardi$^{1}$\\[1ex]
  \small $^{1}$Department of Statistical Sciences, University of Padova, Via C. Battisti 241, Padova, Italy\\[0.5ex]
  \small $^{*}$Corresponding author. E-mail:  \texttt{raul.zanatta@phd.unipd.it}}
\date{December 2026}

\maketitle

\begin{abstract}
Co-clustering provides a compact representation of a data matrix by simultaneously grouping its rows and columns into blocks of similar values. The most established approach, the latent block model, characterizes each block through a parametric distribution, typically Gaussian. When the block distributions depart from the assumed parametric form, exhibiting skewness, heavy tails, or heterogeneity, genuine blocks may be split into multiple groups, leading to an overestimation of the number of blocks. 
We propose a nonparametric latent block model that extends the principles of modal clustering to the co-clustering setting. Blocks are required to be unimodal rather than homogeneous: each is characterized by a mode of its density, which is estimated nonparametrically through kernel methods without imposing a specific distributional shape. The model is estimated via a Modal EM algorithm that jointly estimates the block densities, determines row and column partitions, and the number of blocks, and whose optimality properties are proven. As a by-product, outlying cells are flagged. Simulations and real data applications show that the method is highly competitive, recovering readily interpretable structures. 

\medskip
\noindent\textbf{Keywords:} Co-clustering, EM algorithm, Kernel density estimation, Latent block model, Modal clustering
\end{abstract}

\section{Introduction}
Designed to identify homogeneous groups of either subjects or variables, clustering methods play a central role in statistics due to their ability to summarize data, reduce dimensionality, and uncover hidden patterns. 
Density-based clustering provides a principled formalization of the problem by defining groups in terms of features of the underlying probability density. Within this framework, the model-based formulation typically identifies clusters with the components of a parametric mixture model, whereas the modal formulation associates clusters with the modal regions of the density, usually estimated nonparametrically. Both approaches provide a clear population target, allow classification beyond the observed data, and naturally incorporate the choice of the number of groups into the modeling process.

When confronted with high-dimensional datasets, however, both formulations encounter substantial limitations. Besides the well-known curse of dimensionality, the assumption that all variables contribute to the definition of clusters is often questionable. Rather, subjects may be similar only with respect to subsets of variables, while variables may exhibit similar patterns only across subsets of observations. In such settings, a global partition of the observations may fail to capture the underlying structure of the data. A rich body of literature has therefore developed around the identification of coherent submatrices within a data matrix. This task is known by various names, including biclustering, co-clustering, and two-way clustering, and generally involves the simultaneous grouping of rows and columns. Depending on the requirements of the application domain, different latent structures may be sought, which can be classified according to the notions of exclusivity and exhaustivity \citep{madeira2004biclustering}. While this taxonomy is not entirely consistent across the literature, the term co-clustering is commonly used when both constraints are enforced, whereas biclustering usually refers to more flexible formulations that relax one or both assumptions. In bioinformatics, methods often fall under the umbrella of biclustering, while co-clustering approaches are more prevalent in areas such as recommender systems, text mining, and network analysis. 

Model-based approaches have been extensively developed in this direction, leading to various frameworks to handle a wide variety of data types and dependence structures. Flexible biclustering structures have been investigated through several probabilistic formulations, with the Plaid model \citep{plaid} pioneering a fruitful strand of additive models developed under both frequentist and Bayesian paradigms, later extended to multiplicative structures such as FABIA \citep{fabia}. In the co-clustering setting, the latent block model and its numerous extensions \citep{govaert2013co} have become the dominant paradigm for modeling mutually exclusive and exhaustive row and column partitions, splitting the data into blocks organized in a checkerboard structure. 

In contrast, modal approaches have received little attention in the context of either co-clustering or biclustering. Yet, the modal paradigm offers an appealing alternative to parametric formulations, as it defines groups through the geometry of the underlying density rather than through a predetermined parametric family. This flexibility is particularly attractive when block distributions exhibit heterogeneous shapes, skewness, heavy tails, or other departures from standard modeling assumptions. 
The aim of this paper is to bridge this gap by extending the modal clustering framework to the co-clustering setting. We propose a nonparametric latent block model where each block is characterized by an unknown unimodal density, estimated directly from the data. The resulting approach retains the population interpretation of modal clustering while providing a flexible framework for the simultaneous identification of row and column groups, whose number is determined within the estimation process. 

The rest of the paper is organized as follows. After reviewing the two elements characterizing the extension, namely modal clustering and the latent block model for model-based co-clustering (Section \ref{sec:background}), we introduce our modal, nonparametric latent block model, describe the estimation procedure and discuss its properties (Section \ref{sec:modalcoc}). We afterward report the results of some empirical work (Section \ref{sec:empirical}) and conclude with some final remarks (Section \ref{sec:concl}). 

\section{Background}\label{sec:background}
\subsection{Modal clustering}

\begin{figure}[tb]
    \centering
\includegraphics[width=0.5\linewidth, height = 3.5cm]{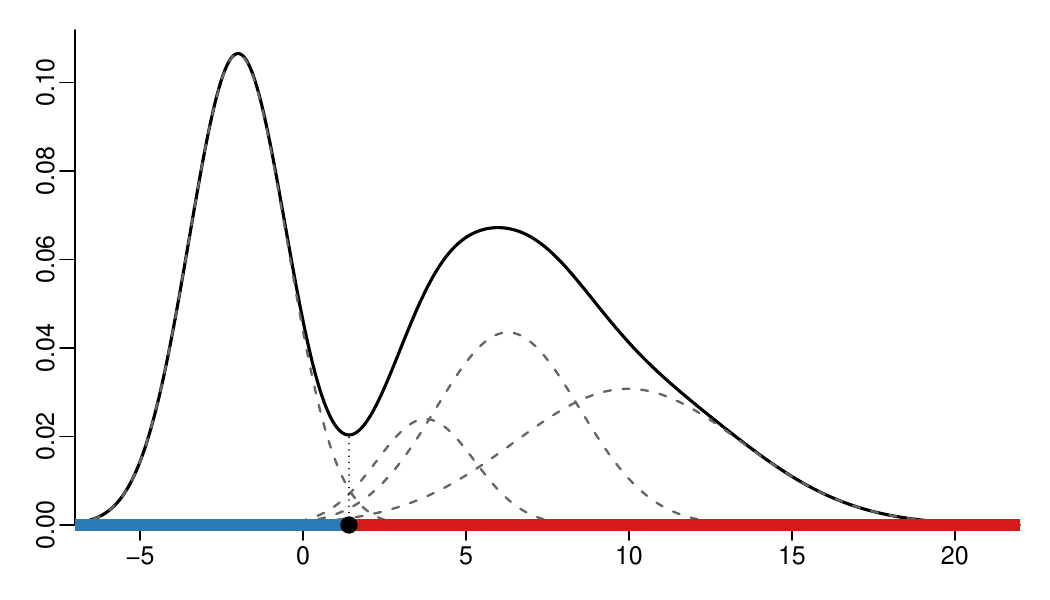}
    \caption{ A univariate density and the partition into its two modal regions (coloured segments), separated by the antimode (black dot). Dashed lines: the components of the generating Gaussian mixture, which would yield four clusters under a model-based notion of cluster.}
    \label{fig:ex_modal}
\end{figure}

The rationale behind the modal approach to clustering is to formalize the intuitive notion of clusters as high density regions within a rigorous probabilistic framework. In this setting, groups are identified with the \emph{modal regions} of the density, with each mode serving as the representative of a cluster. 
\citet{Chacon2015} has developed the theoretical foundations of this idea by borrowing from Morse theory. Let $\mathbf{X}$ be a continuous random vector with probability density function $f\colon\mathcal{D}\subseteq \mathbb{R}^p \rightarrow \mathbb{R}^+$, belonging to the class of Morse functions, i.e., (smooth) functions with nondegenerate critical points. Denote by $\theta_1,\dots, \theta_M$ the modes of $f$ (i.e., its local maxima).  
For a given $\mathbf{x} \in \mathcal D$, it is possible to define the \emph{integral curve} of the density gradient $\nabla f$ as the 
trajectory that is tangent to 
$\nabla f (\mathbf{x})$ and indicates the direction of the function's local maximum increase.
For each mode $\theta_m$, we define its \emph{basin}, or \emph{domain} of attraction, as the set of points whose integral curve eventually converges to $\theta_m$. With these notions at hand, the modal population clustering $\mathcal{D}=\{ \mathcal{D}(\theta_1),\dots,\mathcal{D}(\theta_M) \}$ associated with $f$ is then the set of domains of attraction of the modes of $f$, which, according to the Morse Lemma, form a partition of the whole space $\mathcal D$. Intuitively, if the density is represented as a
mountainous landscape and modes are its peaks, clusters are the ‘‘regions that would be flooded by a fountain emanating from a peak of the mountain range’’ \citep{Chacon2015}.
Figure \ref{fig:ex_modal} provides a simple illustration of these notions in \(\mathbb{R}\), where the domains of attraction of the modes are separated by the local minimum of the density.

Since neither \( f \) nor its modes and basins of attraction are known, the implementation of modal clustering requires both an estimate of the density and an algorithm to identify modal regions.  The modal approach does not rule out the use of parametric densities; however, nonparametric estimators have long been the preferred choice, allowing for the detection of groups with arbitrary shape \citep{menardi2016review}. The most widely used is the kernel estimator:
\begin{equation}\label{eq:kernel}  
\hat{f}_h(\mathbf{x}) = \frac{1}{n}\sum_{i=1}^{n} K_h(\mathbf{x}-\mathbf{x}_i),  
\end{equation}  

where \( \{\mathbf{x}_1, \ldots, \mathbf{x}_n\} \) is a sample from \( \mathbf{X} \), \( K_h(\mathbf{x}) = h^{-p}K\big(h^{-1}\mathbf{x}\big) \), and \( K(\cdot) \) is the kernel, usually a symmetric density, and  \( h \) is a smoothing parameter, which can be generalized to a $p$-dimensional vector or a positive definite bandwidth matrix, with $K_h$ rescaled accordingly. 

The domains of attraction of $\hat f$ can be identified by means of any gradient ascent algorithm. The most widespread version, in this framework, is the \emph{mean-shift} \citep{fukunaga1975estimation}, an iterative algorithm that produces a discretized approximation of the integral curves of the $\mathbf{x}_i
$. Here, we consider an alternative algorithm known as Modal Expectation Maximization \citep[MEM, ][]{Li2007}, which recasts the traditional EM algorithm used in model-based clustering into the modal framework. 
While in the former context the EM aims to maximize the likelihood with respect to the parameters of the assumed mixture model, the MEM leverages the mixture structure of a density estimate to identify its local maxima, i.e., the modes.  Therefore, if the density can be represented as   
$f(\mathbf{x})=\sum_{k=1}^K \pi_k f_k(\mathbf{x})$, 
like a kernel estimate, given a starting value \(x^{(0)}\), the MEM iteratively updates \(x\) toward a nearby mode of \(f\) as follows:

\begin{description}
  \item[\textbf{E-step:}]
  compute the posterior probabilities of the components at the current point,
  \[
  \tau_k^{(t)}=\frac{\pi_k f_k(\mathbf{x}^{(t)})}{f(\mathbf{x}^{(t)})}, \qquad k=1,\dots,K;
  \]
  \item[\textbf{M-step:}]
  update the point by maximizing the weighted log-densities of the components,
  \[
  \mathbf{x}^{(t+1)}=\arg\max_\mathbf{x} \sum_{k=1}^K \tau_k^{(t)}\log f_k(\mathbf{x}).
  \]
\end{description}

Each trajectory $\{x^{(t)}\}$ converges to a stationary point (typically a local mode)
of the estimated density, and the induced partition of the sample space defines
a modal clustering. Note that when $f$ is the kernel estimate
\eqref{eq:kernel}, the components are the $n$ kernels, with weights $1/n$, and for Gaussian kernels, the update step reduces to the iteration of the well-known mean-shift clustering.

\subsection{Model-based co-clustering}\label{sec:mbcoc}

The \emph{Latent Block Model} (LBM) provides a probabilistic representation for co-clustering a data matrix 
\( \mycallib{x} = (x_{ij})_{n \times p} \) by introducing two latent classification schemes: 
one over the rows and one over the columns. 
Let \( \mathbf{z}_i \in \{0,1\}^K \) denote the latent row-class label for observation \( i \), 
and \( \mathbf{w}_j \in \{0,1\}^L \) the latent column-class label for variable \( j \), modeled as independent multinomial variables with
$
\mathbb{P}(z_{ik} = 1) = \pi_k,\, \mathbb{P}(w_{j \ell} = 1) = \rho_\ell,
$
$\pi_k, \rho_\ell > 0$, and $\sum_k \pi_k = \sum_\ell \rho_\ell = 1$. The cross products between the two latent variables  \((\mathbf{z}_i, \mathbf{w}_j)\) identify the \( K \times L \) co-clusters or blocks of  $\mycallib{x}.$ 

The model assumes independence between row and column labels; conditionally on the latent labels, the entries \( x_{ij} \) are assumed to be mutually independent, with a common distribution:
\begin{equation}\label{eq:fcella}
x_{ij} \mid ({z}_{ik} = 1, {w}_{j\ell} = 1) \sim f_{k\ell}(\cdot),
\end{equation}

where \(f_{k\ell}(\cdot) = f(\cdot,\theta_{k\ell})\) belongs to some parametric family and is characterized by its own parameters.
The double mixture $\sum_{k=1}^{K}\sum_{\ell=1}^{L}\pi_k\rho_\ell f_{k\ell}(x ),$ with weights varying for the row and column clusters, then provides an easy interpretation for the marginal model of a cell $x$. However, to account
for the typical constraint of co-clustering, i.e. that cells in the same row share $\mathbf{z}_i$ and cells in
the same column share $\mathbf{w}_j$, we rather consider the joint density of the random matrix $\mycallib{X}$, of which \(\mycallib{x}\) is a realization, that under model assumptions can be written as

\begin{equation}
\begin{aligned}
f_\mycallib{X}(\mycallib{x} \mid \Theta)&=\sum_{(\mathbf{z},\mathbf{w})} p(\mathbf{z})\,p(\mathbf{w})\,f(\mycallib{x}\mid \mathbf{z},\mathbf{w})\\
&=\sum_{(\mathbf{z},\mathbf{w})}\prod_{i,k}\pi_k^{z_{ik}}\prod_{j,\ell}\rho_\ell^{w_{j\ell}}\prod_{i,j,k,\ell} f_{k\ell}(x_{ij})^{z_{ik}w_{j\ell}},
\end{aligned}
\label{eq:matrixdensity}
\end{equation}

where \(\Theta = \{\pi_k, \rho_\ell, \theta_{k\ell}\} \) is the full parameter set.

Block identification can be framed as a model parameter estimation problem, typically performed via maximum likelihood.
In principle, the 
\emph{Expectation--Maximization} (EM) algorithm could be applied, treating \((\mathbf{z}_i, \mathbf{w}_j)\) as missing data. 
However, the joint posterior distribution of \((\mathbf{z}, \mathbf{w})\) does not factorize, 
which makes the exact E-step computationally intractable.  
Hence, several approximate inference schemes have been proposed.
The \emph{Classification EM} (CEM) algorithm replaces the expectation of the latent variables by hard assignments, 
leading to an alternating optimization procedure that is computationally efficient but sensitive to initialization. 
The \emph{Stochastic EM} algorithm replaces the E-step by simulating the labels from their conditional distributions, and the \emph{Variational EM} (VEM) introduces a factorized variational approximation of the joint posterior 
\(p(\mathbf{z}, \mathbf{w}\mid \mycallib{x})\), yielding a tractable lower bound to the log-likelihood (the evidence lower bound, ELBO).

Regardless of the specific estimation algorithm, unit allocation is carried out via the maximum posterior rule into row and column clusters and the numbers of groups $K$ and $L$ are selected by model selection criteria such as the ICL \citep{biernacki2000}.

\section{Modal co-clustering}\label{sec:modalcoc}
\subsection{The nonparametric latent block model}\label{sec:nlbm}

The Nonparametric Latent Block Model (NLBM) represents a novel extension of the co-clustering paradigm, designed to bridge the gap between the parsimony of the LBM and the flexibility of modal clustering.
Given a data matrix $\mycallib{x} = (x_{ij})_{n \times p}$ and latent partitions $(\mathbf{z}, \mathbf{w})$, the NLBM stems from the same assumptions as its parametric counterpart: row labels ${\bf z}_i \in \{0, 1\}^K$ and column labels ${\bf w}_j \in \{0, 1\}^L$ are marginally independent, with probabilities $\pi_k$ and $\rho_\ell$, respectively, and the 
observations $x_{ij}$ are independent conditional on the latent labels. The block homogeneity assumption of standard LBM, however, is here relaxed to a block unimodality assumption: rather than belonging to a specific parametric family, the observations within block $(k, \ell)$ are assumed to be generated from the same unimodal distribution $f_{k\ell}$, and every cell in the block belongs to the domain of attraction of its respective mode $\theta_{k\ell}$. 
The resulting marginal density $f(x_{ij})=\sum_{k=1}^{K}\sum_{\ell=1}^{L}\pi_k\rho_\ell f_{k\ell}(x_{ij})$ is a double mixture of unimodal densities.

However, like the parametric case, the marginal density does not account for the checkerboard structure of co-clustering; hence, we rather target the density $f_{\mycallib{X}}(\mycallib{x})$ of the data matrix, which takes the same form as \eqref{eq:matrixdensity}. Note that such density is itself a mixture model whose components $f(\mycallib{x}| \mathbf{z}, \mathbf{w}) = \prod_{i,j,k,\ell} f_{k\ell} (x_{ij})^{z_{ik}w_{j\ell}}$ have a single mode, namely the matrix with entries $\sum_{k,\ell} z_{ik}w_{j\ell}\,\theta_{k\ell}$, which are constant within each block. Hence, knowing the modes of the components of $f_{\mycallib{X}}(\mycallib{x})$ allows us to know also the modes $(\theta_{k\ell})$ of the $f_{k\ell}(\cdot)$. 

The co-clustering is determined by estimating the mode of $f_{\mycallib{X}}(\cdot)$ in whose domain of attraction $\mycallib{x}$ lies, and the row and column partitions are given by the pair $(\mathbf{z}, \mathbf{w})$ whose component dominates at that mode, that is, maximizes the posterior probability. 

With respect to the modal paradigm, not only do we retain the notion of a cluster as a modal region, but we also maintain a nonparametric estimation approach. We consider the plug-in estimator
\begin{equation}\label{eq:matrixdensityhat}
\hat f_\mycallib{X}(\mycallib{x})=\sum_{(\mathbf{z},\mathbf{w})} \prod_{i,k}\hat\pi_k^{z_{ik}}\prod_{j,\ell}\hat\rho_\ell^{w_{j\ell}}\prod_{i,j,k,\ell} \hat f_{k\ell}(x_{ij})^{z_{ik}w_{j\ell}},
\end{equation}

where, for a given partition $(\mathbf{\tilde z}, \mathbf{\tilde w})$
\begin{equation}\label{eq:hatf_blocco}\hat f_{k\ell}(x)=\hat f_{k\ell}(x; h_{k\ell}, \mathbf{\tilde z}, \mathbf{\tilde w})= (n_kp_\ell)^{-1}\sum_{i,j} \tilde z_{ik}\tilde w_{j\ell}K_{h_{k\ell}}(x-x_{ij})
\end{equation}
is the kernel estimate built solely on the $n_kp_\ell$ observations in block $(k,\ell)$, $n_k$ and $p_\ell$ being the group sizes in $(\tilde{\mathbf z},\tilde{\mathbf w})$, and $\hat\pi_k=n_k/n$, $\hat\rho_\ell=p_\ell/p$. 
The estimator is adaptive since the smoothing parameter $h_{k\ell}$ of each observation depends on the block it belongs to, yet it is parsimonious: there are $K\times L$ smoothing parameters, a number that grows with neither $n$ nor $p$, whereas an adaptive estimator with observation-specific bandwidths would require $n p$ of them.

While $f_{\mycallib{X}}(\cdot)$ is a density on $\mathbb{R}^{np}$, it depends on the model only through the $\pi_k$'s, $\rho_\ell$'s, and the $K\times L$ univariate densities $f_{k\ell}$. Hence, its estimation reduces to estimating the block densities, and this is how the latent structure circumvents the curse of dimensionality.

However, neither the block estimates nor $\hat f_{\mycallib{X}}(\cdot)$ can be computed directly as they require knowledge of the unknown partitions.
This gives rise to a vicious circle where the density estimate needed to identify the blocks depends itself on the partitions, in a manner analogous to what occurs with the complete-data likelihood in an EM algorithm or in a standard LBM.

\subsection{The estimation algorithm}
\label{sec:algorithm}

Since estimating the density and climbing its modes to find the partitions are intertwined tasks, the circularity is broken by addressing them jointly through an iterative procedure built on its parametric counterpart. We refer to this procedure as ME2M because, as will become clear later, it has the structure of a Modal EM with two maximization steps. 

Starting from an initial partition of rows and columns, the algorithm iteratively alternates between density estimation, ascent towards the modes of the estimated density, and partition updates based on the new cell positions. By taking one step at a time in each task, it allows ascent trajectories to adapt dynamically as both the density estimate and the partitions evolve, so that each task can benefit from the progress made by the others at every iteration.

Let \(\mycallib{x}^{(0)}=\mycallib{x}\), and denote the initial labelings by \({\bf z}^{(0)}\) and \({\bf w}^{(0)}\), the alternating steps at iteration \(t\) are detailed below. 

\paragraph{Step 1 (M-step): density estimation.}
The first step is the analog of the M-step of the LBM, where the block parameters are estimated given the current partitions. It estimates the elements
on which \eqref{eq:matrixdensityhat} depends: the vector $\mathbf{h}=(h_{k\ell})$ of smoothing parameters, which determine the block estimates $\hat f_{k\ell}$, and the row and column proportions $\pi_k$'s, $\rho_\ell$'s.  

Since in the co-clustering setting the $f_{k\ell}$'s are univariate and unimodal, selecting the smoothing amount is expected to be relatively straightforward, and we might take advantage of the widely established literature. Sensible bandwidth selectors would be, for example, either the asymptotically optimal bandwidth for normal data or the critical bandwidth of \citet{Silverman1981}. However, an overly small bandwidth may create spurious modes, which contradict block unimodality and break the checkerboard pattern typical of co-clustering; on the other hand, one would always obtain a unimodal block density by oversmoothing, since, at least for certain kernels such as the Gaussian, the number of modes is non-increasing in the amount of smoothing \citep{Silverman1981}, but at the expense of fit to the data. The choice of $\mathbf{h}$ thus comes down to balancing fit and unimodality. To this end, we set
\begin{equation}
\mathbf{h}^{(t)}=\operatorname*{arg\,max}_{\mathbf{h}}\Big\{\mathcal{L}(\mathbf{h};\mathbf{z}^{(t-1)},\mathbf{w}^{(t-1)})-\lambda\sum_{k,\ell}\mathrm{Pen}(h_{k\ell})\Big\},
\label{eq:bandwidth}
\end{equation}
where $\mathcal L(\mathbf{h};\mathbf{z},\mathbf{w})$ is the complete-data log-likelihood, $\mathrm{Pen}$ is a penalty that discourages multimodal block estimates, and $\lambda>0$ controls its weight. 
As for the penalty, we adopt
\begin{equation*}
\mathrm{Pen}(h_{k\ell})\propto \int\big(\hat f_{k\ell}''(x;h_{k\ell})\big)_+\,dx,
\end{equation*}
where the proportionality scales with the variance of $\mycallib{x}$ to make it independent of the scale of the data, and $(\cdot)_+$ denotes the positive part of the estimated second derivative of the block density. The integral then measures the convexity of $\hat f_{k\ell}$: for unimodal densities, the positive curvature is confined to the tails, whereas additional modes increase the integral through the convex regions between them. See also the discussion in Section~\ref{sec:discussion}.

As for the main term of \eqref{eq:bandwidth}, the likelihood of a kernel density estimate, when evaluated at the observations used to construct it, is known to increase as the smoothing decreases, becoming unbounded in the limit. Although the faster growth of the penalty would suffice to prevent this degeneracy, the fit term would still favor ever less smoothing, and the selected bandwidth would be governed by the penalty rather than by the fit to the data.
For this reason, we consider a leave-one-out cross-validated version of the log-likelihood:
\begin{equation*}
\mathcal{L}(\mathbf{h};\mathbf{z}^{(t-1)},\mathbf{w}^{(t-1)})=\sum_{i,k} z_{ik}^{(t-1)}\log\pi_k+\sum_{j,\ell} w_{j\ell}^{(t-1)}\log\rho_\ell+\sum_{i,j,k,\ell} z_{ik}^{(t-1)}w_{j\ell}^{(t-1)}\log\hat f_{k\ell}^{-ij}(x_{ij};h_{k\ell}),
\end{equation*}
where $\hat f_{k\ell}^{-ij}$ is the block estimate computed by leaving out $x_{ij}$. In this form, the log-likelihood has an interior maximum and measures the fit to the data \citep{Duin1976}, while the penalty shifts its maximum towards unimodal solutions: the criterion thus reconciles the tension between fit and unimodality.

Since the terms involving the proportions do not depend on $\mathbf{h}$, the criterion is separable: each $h_{k\ell}$ is chosen through one-dimensional optimization using only the data in the corresponding block. Conditioning on the current partitions makes the blocks disjoint and the estimation computationally tractable, as in the parametric block CEM \citep{GovaertNadif2003}.

Within this step, the proportions are also estimated, as group frequencies on the same partition:
\begin{equation*}
\pi_k^{(t)}=\frac{n_k}{n},\qquad \rho_\ell^{(t)}=\frac{p_\ell}{p},
\end{equation*}
where $n_k$ and $p_\ell$ are the group sizes in $(\mathbf{z}^{(t-1)},\mathbf{w}^{(t-1)})$. Both the block densities and the proportions in \eqref{eq:matrixdensityhat} are thus estimated on the same partition; possible groups that have become empty have a zero proportion and are removed.

\paragraph{Step 2 (M-step): mode climbing.}
The second step introduces the modal ingredient. It is a further M-step, aimed in this case not at maximizing the likelihood but at climbing $\hat f_{\mycallib{X}}$ towards the mode in whose domain of attraction $\mycallib
{x}$ lies. At each iteration, the positions of the cells, initially equal to $\mycallib{x}$, move one step in that direction. Since $\hat f_{\mycallib{X}}$ is a mixture, the ascent follows the Modal EM \citep{Li2007}: the present step is its M-step, and Step~3 its E-step.

Formally, the ascent takes place in $\mathbb{R}^{np}$, but the structure of the model reduces it to univariate ascents, one per cell. Given a pair of partitions, the estimated density of the matrix $\hat f(\mycallib{x}\mid \mathbf{z},\mathbf{w})$ is the product of the cell-specific factors $\hat f_{k\ell}(x_{ij})$, as in \eqref{eq:matrixdensityhat}. If the partitions were known, $\hat f_{\mycallib{X}}$ would reduce to this single component, and climbing it would amount to climbing the density of each cell's own block, up to the matrix that assigns to every cell of block $(k,\ell)$ the mode $\hat\theta_{k\ell}$ of $\hat f_{k\ell}$.
Since the partitions are unknown, each cell climbs the expectation, with respect to the partitions, of its own conditional log-density, $\sum_{k,\ell}\tau_{ik}\gamma_{j\ell}\log\hat f_{k\ell}(x_{ij})$, where $\tau_{ik}$ and $\gamma_{j\ell}$ are the posterior probabilities that its row belongs to group $k$ and its column to group $\ell$, made explicit in the E-step. However, since the $\hat f_{k\ell}$ are themselves mixtures of kernels, the M-step of the MEM has no closed form. As in a generalized EM, we instead update the positions so that the objective does not decrease. For Gaussian kernels, the update takes the form
\begin{equation}
\hspace{-1.1em} x_{ij}^{(t)}=\frac{\sum_{k,\ell}\tau_{ik}^{(t-1)}\gamma_{j\ell}^{(t-1)}h_{k\ell}^{-2}M_{k\ell}\big(x_{ij}^{(t-1)}\big)}{\sum_{k,\ell}\tau_{ik}^{(t-1)}\gamma_{j\ell}^{(t-1)}h_{k\ell}^{-2}},
\quad
M_{k\ell}(x)=\frac{\sum_{i',j'} z_{i'k}^{(t-1)} w_{j'\ell}^{(t-1)} K_{h_{k\ell}}(x-x_{i'j'})\,x_{i'j'}}{\sum_{i',j'} z_{i'k}^{(t-1)} w_{j'\ell}^{(t-1)} K_{h_{k\ell}}(x-x_{i'j'})}
\label{eq:M2step}
\end{equation}
where $h_{k\ell}=h_{k\ell}^{(t)}$ and $M_{k\ell}(x)=x+h_{k\ell}^2\hat f_{k\ell}'(x)/\hat f_{k\ell}(x)$ is a step along the normalized gradient of $\hat f_{k\ell}$, i.e. the point reached by a mean-shift step. The new position is an average of the destinations of the block mean-shifts weighted by the membership probabilities. If the row and the column are assigned with certainty to block $(k,\ell)$, the step coincides with an ordinary mean-shift step on $\hat f_{k\ell}$, and the cell converges to the mode $\hat\theta_{k\ell}$. Update \eqref{eq:M2step} is derived in the proof of Proposition 1 (Appendix \ref{app:proofs}).

\paragraph{Step 3 (E-step): partition update.}
The third step is the E-step of the MEM, and it updates the partitions in light of the density estimate and the ascent carried out in the previous steps. It evaluates, at the current positions $\mycallib{x}^{(t)}$, the membership probabilities of rows and columns that enter \eqref{eq:M2step} at the next iteration.

As in the LBM, exact computation is not feasible: rows and columns are coupled through the matrix, and the conditional distribution of the pairs of partitions given the positions does not factorize into a distribution over the rows and one over the columns. We therefore adopt the variational approximation of \citet{GovaertNadif2005}, which replaces it with the product of two independent distributions, one over the rows and one over the columns. The resulting membership probabilities $\tau_{ik}$ and $\gamma_{j\ell}$ are updated as
\begin{equation}
\begin{aligned}
\tau_{ik}^{(t)}&\propto\pi_k^{(t)}\exp\Big(\sum_{j,\ell}\gamma_{j\ell}^{(t-1)}\log\hat f_{k\ell}^{(t)}\big(x_{ij}^{(t)}\big)\Big),\\
\gamma_{j\ell}^{(t)}&\propto\rho_\ell^{(t)}\exp\Big(\sum_{i,k}\tau_{ik}^{(t)}\log\hat f_{k\ell}^{(t)}\big(x_{ij}^{(t)}\big)\Big).
\end{aligned}
\label{eq:estep}
\end{equation}
The probability that row $i$ belongs to group $k$ depends on how plausible all the cells in the row are under the block densities; the same holds for the columns. By assigning each row and each column to the group with the highest probability, row and column partitions $(\mathbf{z}^{(t)},\mathbf{w}^{(t)})$, and hence a checkerboard structure, are defined.

Compared with the VEM update equations for the LBM, however, the probabilities are evaluated at the positions $x_{ij}^{(t)}$ reached rather than at the observed data: it is this choice, discussed in Section~\ref{sec:properties}, that makes the co-clustering modal.

Algorithm~\ref{alg:me2m} summarizes the procedure. 
\begin{algorithm}[t]
\caption{ME2M}
\label{alg:me2m}
\begin{algorithmic}
\Statex \textbf{Input:} $\mycallib{x}$, $(\mathbf{z}^{(0)},\mathbf{w}^{(0)})$, $\lambda$
\Statex Set $\mycallib{x}^{(0)}=\mycallib{x}$, $\boldsymbol{\tau}^{(0)}=\mathbf{z}^{(0)}$, $\boldsymbol{\gamma}^{(0)}=\mathbf{w}^{(0)}$.
\For{$t=1,2,\ldots$ until convergence}
  \State\textbf{Step 1 (M):} for all $k,\ell$, with $n_k=\sum_i z_{ik}^{(t-1)}$, $p_\ell=\sum_j w_{j\ell}^{(t-1)}$:
  \Statex \hspace{\algorithmicindent} 
$\pi_k^{(t)}=n_k/n$, \quad $\rho_\ell^{(t)}=p_\ell/p$,
  \Statex \hspace{\algorithmicindent} 
$h_{k\ell}^{(t)}=\arg\max_h\Big\{\sum_{i,j} z_{ik}^{(t-1)} w_{j\ell}^{(t-1)}\log \hat f_{k\ell}^{-ij}(x_{ij};h)-\lambda\,\mathrm{Pen}(h)\Big\}$,
  \Statex \hspace{\algorithmicindent} 
$\hat f_{k\ell}^{(t)}(x)=(n_k p_\ell)^{-1}\sum_{i,j} z_{ik}^{(t-1)} w_{j\ell}^{(t-1)} K_{h_{k\ell}^{(t)}}(x-x_{ij})$;
  \State \textbf{Step 2 (M):} for all $i,j$,
  \Statex \hspace{\algorithmicindent} $x_{ij}^{(t)}=\dfrac{\sum_{k,\ell}\tau_{ik}^{(t-1)}\gamma_{j\ell}^{(t-1)}\big(h^{(t)}_{k\ell}\big)^{-2}M_{k\ell}\big(x_{ij}^{(t-1)}\big)}{\sum_{k,\ell}\tau_{ik}^{(t-1)}\gamma_{j\ell}^{(t-1)}\big(h^{(t)}_{k\ell}\big)^{-2}}$, \quad $M_{k\ell}(x)=\frac{\sum_{i',j'} z_{i'k}^{(t-1)} w_{j'\ell}^{(t-1)} K_{h_{k\ell}^{(t)}}(x-x_{i'j'})\,x_{i'j'}}
                  {\sum_{i',j'} z_{i'k}^{(t-1)} w_{j'\ell}^{(t-1)} K_{h_{k\ell}^{(t)}}(x-x_{i'j'})}$;
  \State \textbf{Step 3 (E):} for all $i,k$ and then all $j,\ell$,
  \Statex \hspace{\algorithmicindent} $\tau_{ik}^{(t)}\propto\pi_k^{(t)}\exp\Big(\sum_{j,\ell}\gamma_{j\ell}^{(t-1)}\log\hat f^{(t)}_{k\ell}\big(x_{ij}^{(t)}\big)\Big)$, \quad $\gamma_{j\ell}^{(t)}\propto\rho_\ell^{(t)}\exp\Big(\sum_{i,k}\tau_{ik}^{(t)}\log\hat f^{(t)}_{k\ell}\big(x_{ij}^{(t)}\big)\Big)$,
  \Statex \hspace{\algorithmicindent} $z_{ik}^{(t)}=\mathbf{1}\{k=\arg\max_{k'}\tau_{ik'}^{(t)}\}$, \quad $w_{j\ell}^{(t)}=\mathbf{1}\{\ell=\arg\max_{\ell'}\gamma_{j\ell'}^{(t)}\}$; remove empty groups.
\EndFor
\Statex \textbf{Output:} $(\mathbf{z}^{(t)},\mathbf{w}^{(t)})$ and the matrix of modes $\mycallib{x}^{(t)}$.
\end{algorithmic}
\end{algorithm}

\subsection{Properties of the procedure}
\label{sec:properties}

Overall, the procedure alternates an E-step with two maximization steps, one on the likelihood and one on the density, and can be understood in two ways. On the one hand, it is an extension, with modal assignment, of EM-type algorithms for the LBM: if the positions remained fixed at the data, it would reduce to the estimation of an LBM with nonparametric block densities, a variational E-step and a classification-type step on $\mathbf{h}$; it is the ascent of the positions, and the evaluation of the E-step at them, that make the assignment modal. A row is assigned to the group towards whose modes its cells move: as they approach the modes, the membership probabilities become sharper and the assignment reflects the mode reached rather than the observed value.  On the other hand, it is an extension of the Modal EM to co-clustering: $\hat f_{\mycallib{X}}$ is climbed by the Modal EM, with a variational E-step because the mixture is over pairs of partitions, and the ascent alternates with density estimation via penalized leave-one-out maximum likelihood.

The two readings correspond to the two M-steps, which have different targets, each with its own criterion. The bandwidths are chosen on the data by maximizing the penalized leave-one-out likelihood in \eqref{eq:bandwidth}; the positions move on the estimated density, and their criterion is the density itself. This is the same separation as in classical modal clustering, where the bandwidth is chosen on the data and the modes are sought on the resulting estimate \citep{menardi2016review}. If the partitions were determined by the likelihood of the data, a model-based notion of block would be used, and the modal character would be lost. Besides the simultaneous clustering of rows and columns, what is new with respect to classical modal clustering is that the two tasks are not performed in sequence but are intertwined, because the density, being estimated adaptively, depends on the partitions that the modes define.

Having different targets, the two M-steps do not share a common objective, and the procedure as a whole does not monotonically increase a single criterion as the EM algorithm does. Monotonicity can nonetheless be established for the modal part: for fixed bandwidths and a given partition, Steps~2 and~3 climb the density $\hat f_{\mycallib{X}}$, as stated in the following proposition.

\begin{proposition}
\label{prop:ascent}
For given proportions $\pi_k, \rho_\ell> 0$, pair of partitions $(\mathbf{\tilde z}, \mathbf{\tilde w})$ and bandwidths $h_{k\ell},$ let $\hat f_{k\ell}$ be the block estimates  in \eqref{eq:hatf_blocco} with Gaussian kernel, and
$$\hat f_{\mycallib X}(\mycallib x^{(t)})=\sum_{(\mathbf{z},\mathbf{w})}\prod_{i,k}\pi_k^{z_{ik}}\prod_{j,\ell}\rho_\ell^{w_{j\ell}}\prod_{i,j,k,\ell}\hat f_{k\ell}(x^{(t)}_{ij})^{z_{ik}w_{j\ell}}$$
the current estimate of the density of the data matrix, evaluated at the positions $\mycallib x^{(t)}=(x^{(t)}_{ij})$. For matrices $\boldsymbol{\tau}=(\tau_{ik})$ and $\boldsymbol{\gamma}=(\gamma_{j\ell})$ with nonnegative entries and rows summing to one, let
$$\mathcal F(\boldsymbol{\tau},\boldsymbol{\gamma};\mycallib x^{(t)})=\sum_{i,k}\tau_{ik}\log\pi_k+\sum_{j,\ell}\gamma_{j\ell}\log\rho_\ell+\sum_{i,j,k,\ell}\tau_{ik}\gamma_{j\ell}\log\hat f_{k\ell}(x^{(t)}_{ij})-\sum_{i,k}\tau_{ik}\log\tau_{ik}-\sum_{j,\ell}\gamma_{j\ell}\log\gamma_{j\ell}.$$

Then $\mathcal F(\boldsymbol{\tau},\boldsymbol{\gamma};\mycallib x^{(t)})\le\log\hat f_{\mycallib X}(\mycallib x^{(t)})$. 
Moreover, if $\mycallib x^{(t)}$ is obtained from $\mycallib x^{(t-1)}$ by \eqref{eq:M2step} and $\boldsymbol{\tau}^{(t)}$, $\boldsymbol{\gamma}^{(t)}$ by \eqref{eq:estep}, then
$$\mathcal F(\boldsymbol{\tau}^{(t-1)},\boldsymbol{\gamma}^{(t-1)};\mycallib x^{(t-1)})\le\mathcal F(\boldsymbol{\tau}^{(t-1)},\boldsymbol{\gamma}^{(t-1)};\mycallib x^{(t)})\le\mathcal F(\boldsymbol{\tau}^{(t)},\boldsymbol{\gamma}^{(t-1)};\mycallib x^{(t)})\le\mathcal F(\boldsymbol{\tau}^{(t)},\boldsymbol{\gamma}^{(t)};\mycallib x^{(t)}),$$
where the three inequalities are strict unless $\mycallib x^{(t)}=\mycallib x^{(t-1)}$, $\boldsymbol\tau^{(t)}=\boldsymbol\tau^{(t-1)}$ and $\boldsymbol\gamma^{(t)}=\boldsymbol\gamma^{(t-1)}$, respectively.
\end{proposition}

Essentially, Proposition~\ref{prop:ascent}, proved in Appendix~\ref{app:proofs}, establishes that Steps~2 and~3 increase a lower bound $\mathcal F$ of the log-density, constructed as in the VEM for the LBM by restricting the distribution of the pairs of partitions to a factorized form; for this reason, we refer to $\mathcal F$ as the modal ELBO. When evaluated at the observed data $\mycallib x^{(0)}$, $\mathcal F$ is the criterion of the variational EM for the LBM, with the block estimates $\hat f_{k\ell}$ in place of the parametric block densities. The ME2M evaluates it instead at the current positions, and increases it with respect to the positions in the M-step and with respect to the membership probabilities in the E-step.
Block estimates, bandwidths, and proportions depend on the data and the partitions only; hence they do not depend on the positions, and depend on the membership probabilities only through the partitions. The procedure therefore advances in stages: as long as the partitions $(\mathbf{z}, \mathbf{w})$  do not change, $\hat f_{\mycallib X}$ remains fixed and the lower bound $\mathcal F$ of its logarithm increases; every change in the partitions starts a new stage. If the partitions stabilize, the procedure converges, and the limit has the properties established by the following proposition.

\begin{proposition}
\label{prop:convergence}
Let $(\boldsymbol{\mycallib x}^{(t)},\boldsymbol\tau^{(t)},\boldsymbol\gamma^{(t)},\mathbf z^{(t)},\mathbf w^{(t)})$ be the output of iteration $t$ of the ME2M, and suppose there exists $T$ such that $(\mathbf z^{(t)},\mathbf w^{(t)})=(\tilde{\mathbf z},\tilde{\mathbf w})$ for all $t\ge T$. Let $\tilde{\mathcal F}$ denote $\mathcal F$ computed with the bandwidths that maximize \eqref{eq:bandwidth} for $(\tilde{\mathbf z},\tilde{\mathbf w})$ and with the corresponding group frequencies. Then:

(i) the sequence $\tilde{\mathcal F}(\boldsymbol\tau^{(t)},\boldsymbol\gamma^{(t)};\boldsymbol{\mycallib{x}}^{(t)})$, $t\ge T+1$, is non-decreasing and convergent;

(ii) every limit point $(\boldsymbol{\mycallib{x}}^{*},\boldsymbol\tau^{*},\boldsymbol\gamma^{*})$ of the output sequence 
is a stationary point of $\tilde{\mathcal F}$, and $(\tilde{\mathbf z},\tilde{\mathbf w})$ assign each row and each column to the group with the largest $\tau^{*}_{ik}$ and $\gamma^{*}_{j\ell}$.
\end{proposition}

In practice, Proposition~\ref{prop:convergence}, proved in Appendix~\ref{app:proofs}, establishes that, once the partition is stable, the bandwidths are optimal for the final partition, and the final partitions are the ones read off at the stationary points reached with those bandwidths. The block densities are thus estimated on the blocks that their modes identify, which resolves the vicious circle described in Section~\ref{sec:nlbm}.
When the membership probabilities of a row and of a column are concentrated on one block, the stationary point reached by the cell is a stationary point of that block's density, typically its mode $\hat\theta_{k\ell}$, with the same guarantees as Gaussian mean-shift \citep{CarreiraPerpinan2007}. By contrast, the limit is not a maximum of the data likelihood with respect to the partitions, nor could it be without giving up the modal character.

A further property of the procedure is that, as in modal clustering, the blocks are intrinsic features of the density, and their number is determined by the procedure rather than fixed in advance. In practice, one starts from overestimated $K$ and $L$: since the membership probabilities are evaluated at the positions, rows from groups with the same block modes converge to the same modal values, receive the same probabilities, and merge into a single group, while the other groups become empty and are removed; the same holds for the columns.

\subsection{Discussion}
\label{sec:discussion}

In this section, we discuss and delve into key aspects of the proposed methodology, highlighting some conceptual and operational implications.

\emph{Modal blocks.}  The NLBM extends the modal clustering paradigm to co-clustering both in the estimation approach, which is nonparametric, and in the notion of group, which is its most original aspect.  In the parametric approach, a group is the set of observations generated by the same mixture component, and each observation is assigned to the component with the highest posterior probability. In the modal approach, a group is the domain of attraction of a mode of the density, regardless of how the density decomposes into components \citep{Chacon2015, menardi2016review}. The two notions essentially coincide when the groups are well separated and each component generates a distinct mode. Otherwise, the parametric partition depends on the chosen model: a group whose shape the components cannot capture may be split over several of them, and unbalanced components may be separated differently in the low-density regions between modes, whereas a modal group comprises all the components that do not generate distinct modes. 

In the NLBM, the modal notion is carried over to the matrix through the density $f_{\mycallib X}$: the partitions are determined by the mode of $f_{\mycallib X}$ in whose domain of attraction the observed matrix lies, rather than by the posterior probabilities evaluated at the data, as in the LBM. Compared with the LBM, rows and columns in low-density regions may therefore be assigned differently, and groups of rows or columns with the same block modes are merged even when their densities have different shapes. The modal character is also reflected in the output: besides the partitions, the ME2M returns the matrix of modes, in which the checkerboard structure is favored but not imposed. Cells climb individually, and the matrix records departures from the checkerboard: an ambiguous row or column drives its cells towards compromise values between different modes, signaling structural uncertainty, whereas a block density that has remained multimodal may hold a cell on a secondary mode, flagging it as an outlier.

\emph{Bandwidth selection.}
In criterion \eqref{eq:bandwidth}, the penalty encourages, without imposing, the unimodality of the block densities. Unlike classical roughness penalties \citep{GoodGaskins1971,Silverman1982}, which are also based on the second derivative but aim at discouraging the overall irregularity of the estimate, our penalty accounts for only the positive part of $\hat f''$, which penalizes the convexity typical of the valleys between modes. 

By scaling the penalty with the variance of $\mycallib{x}$, the criterion is made invariant to the unit of measurement.
However, the normalization is global, so a block with little dispersion relative to the whole matrix receives a relatively stronger penalty and is smoothed more; block-wise normalization would avoid this effect at the cost of greater instability in small blocks.  

As in any penalized criterion, the weight $\lambda$ governs the trade-off between fit and unimodality. In applications, we adopted a rule of thumb inspired by the BIC penalty, which in the present setting translates into $\lambda=\log(np)$, leading to overall satisfactory performance; a sensitivity analysis with respect to this choice nevertheless remains advisable. 

The fitting component of the criterion is the leave-one-out likelihood, adopted here because, unlike the likelihood computed on the same data used for estimation, it has an interior maximum and measures the fit to the data in terms of Kullback--Leibler divergence \citep{Hall1987}. It has, however, a well-known limitation: with densities whose tails are heavier than those of the kernel, extreme observations dominate the criterion, eventually leading to overestimate the bandwidths. In such cases a kernel with heavier tails is expected to mitigate the problem.

\emph{VEM- and CEM-type approximations.}
As in the LBM, in the ME2M, the joint posterior distribution of
$(\mathbf{z}, \mathbf{w})$ does not factorize because rows and columns are coupled through the matrix. Hence, the exact E-step, which would require summing over $K^nL^p$ configurations, is not feasible. To circumvent the problem, the ME2M combines two different approximations of the EM algorithm. The E-step and the M step for density ascent follow a variational (VEM) approximation: the membership probabilities are soft, so that the ascent of each cell is driven by all the block densities, not only by that of its current block, and rows and columns can move towards the modes of another group.  
 Density estimation, instead, follows the logic of a CEM algorithm: bandwidths, block densities and proportions are computed on the hard partition. In principle, the VEM could be adopted in the estimation as well, with kernel estimates weighted by the membership probabilities, in the spirit of the nonparametric clustering approach proposed by \citet{Benaglia2009}. However, the computational cost would increase by a factor of up to $(KL)^2$, because each block density would have to be estimated on all the cells. Above all, the CEM-like assignment allows the density to remain fixed until the partition changes, which is what Propositions~\ref{prop:ascent} and~\ref{prop:convergence}, and hence the ascent guarantee, rest on.  
 The adopted solution has its limitations too. The ascent concerns the modal ELBO rather than the density, so that the limit is a stationary point of $\mathcal F$ and only approximately a mode of $\hat f_{\mycallib X}$: this is the price of the variational approximation, as in the VEM. Since density estimation and the E-step follow different criteria, stabilization of the hard partition is not guaranteed, unlike in block CEM, where a single criterion increases in both steps \citep{CeleuxGovaert1992}, and the algorithm may cycle among partitions. Finally, the solution is path-dependent: the final partition may differ, in a few rows or columns, from the one that a Modal EM with the final density held fixed would produce starting again from the data, and comparing the two is a useful practical check.

\section{Empirical work}\label{sec:empirical}
\subsection{Simulations}
\label{sec:simulations}

We ran a simulation study to assess how well the proposed procedure recovers the block structure of a data matrix, both in absolute terms and compared with its parametric competitor, the Gaussian LBM. Evaluation is carried out for data structures varying in the number and proportions of row and column groups, the shape of the block densities, the degree of separation between blocks, and the matrix dimension.
We consider three matrix sizes, $n \times p \in \{50 \times 20$, $50 \times 50$, $100 \times 100$\}, and four scenarios. In every scenario the data are generated from a block structure with multinomial latent row and column labels, as in a latent block model. Given the labels, the entries are independent and follow a unimodal block density, detailed in Table~\ref{tab:simulazioni}. The rationale of each scenario is discussed in the following.
\begin{itemize}
\item[S1] Rows are split into $K = 3$ row groups with unbalanced proportions and $L = 2$ balanced column groups, and we consider Gaussian blocks having distant means and heterogeneous variances. Each block has a single mode distinct from those of the other blocks, so the parametric and the modal notions of cluster are essentially the same. The scenario serves as a benchmark,  allowing us to check whether the nonparametric approach pays a price when the parametric model is correct and the blocks are well separated. 
\item[S2] We consider $2 \times 2$ blocks with unbalanced proportions: two blocks have heavy tails, and two are strongly skewed in opposite directions. Each block is unimodal, with a mode distinct from those of the other blocks. This scenario serves to evaluate the methods under departures from normality within the blocks, contrasting a notion of a cluster tied to a parametric family with one tied to the modes of the block densities. 
\item[S3] Here, $2\times 2$ balanced Gaussian blocks are arranged so that the two diagonal blocks share the same density, and so do the two off-diagonal ones: every row and every column thus has the same marginal distribution, and the groups can only be detected by considering rows and columns jointly. The two densities have close modes and different spreads, so that the blocks overlap strongly. This scenario allows us to evaluate the methods with weakly separated blocks, under the correct parametric model.
\item[S4] In the last scenario the matrix is a single block generated from a skewed distribution, hence there is no block structure. It allows us to evaluate whether the methods detect spurious groups, and in particular, whether the skewness of the distribution leads them to split a population that has a single mode.
\end{itemize}

Each combination of size and scenario is replicated 100 times.
The \texttt{R} code for the NLBM is available on the authors' webpage. The procedure is initialized with $K_0 = L_0 = 10$ row and column groups obtained by $k$-means on the rows and on the columns of the data matrix. Groups that become empty during the iterations are dropped, so the numbers of groups $K$ and $L$ are estimated as part of the fit. The bandwidth of each block is selected by the penalized leave-one-out likelihood criterion in \eqref{eq:bandwidth}, with the curvature penalty weighted by $\lambda = \log(np)$.  The Gaussian LBM with group-specific proportions and block-specific variances is fitted with the \texttt{R} package \texttt{blockcluster} \citep{blockcluster} for all pairs $(K, L) \in \{1, \dots, 10\}^2$ and selected to maximize the ICL criterion. 

The agreement between the estimated and the true co-clustering is measured by the co-clustering adjusted Rand index \citep[CARI,][]{robert2021}, computed on the $np$ cells of the matrix, with each cell labelled by its pair (row group, column group). The CARI takes value 1 when both the row and the column partitions are recovered exactly, and it accounts for the estimated numbers of groups, so it penalizes both over- and under-segmentation.  Note that when one of the partitions compared by the CARI has a single cluster, the index is 1 or 0 according to whether the other has one cluster or more; in S4, its mean is thus the proportion of replications in which the numbers of groups are correctly estimated. 
\begin{table}[h!]
\centering
\setlength{\tabcolsep}{3pt}
\begin{tabular*}{\textwidth}{@{\extracolsep{\fill}}cccc@{}}
\toprule
\begin{tabular}[t]{@{}l@{}}\textbf{S1} \\[-4pt] \makebox[0.3188\textwidth][r]{\includegraphics[width=0.3188\textwidth, height=5cm]{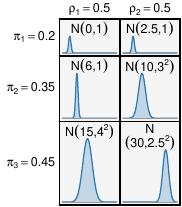}}\end{tabular} & \begin{tabular}[t]{@{}cc@{}}
NLBM & LBM \\ \midrule
\multicolumn{2}{c}{\footnotesize $50 \times 20$} \\
1.00 & 0.96 \\
(0.00) & (0.07) \\
\multicolumn{2}{c}{\footnotesize $50 \times 50$} \\
1.00 & 0.97 \\
(0.00) & (0.06) \\
\multicolumn{2}{c}{\footnotesize $100 \times 100$} \\
1.00 & 0.98 \\
(0.00) & (0.05) \\
\end{tabular} & \begin{tabular}[t]{@{}l@{}}\textbf{S2} \\[-4pt] \makebox[0.2667\textwidth][r]{\includegraphics[width=0.2667\textwidth, height=5cm]{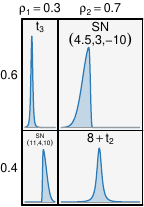}}\end{tabular} & \begin{tabular}[t]{@{}cc@{}}
NLBM & LBM \\ \midrule
\multicolumn{2}{c}{\footnotesize $50 \times 20$} \\
1.00 & 0.70 \\
(0.01) & (0.18) \\
\multicolumn{2}{c}{\footnotesize $50 \times 50$} \\
1.00 & 0.58 \\
(0.00) & (0.15) \\
\multicolumn{2}{c}{\footnotesize $100 \times 100$} \\
1.00 & 0.36 \\
(0.00) & (0.10) \\
\end{tabular} \\
\addlinespace[8pt]
\begin{tabular}[t]{@{}l@{}}\textbf{S3} \\[-4pt] \makebox[0.3188\textwidth][r]{\includegraphics[width=0.29\textwidth, height=5cm]{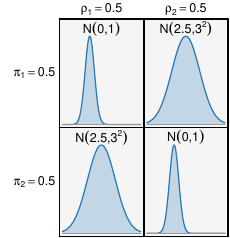}}\end{tabular} & \begin{tabular}[t]{@{}cc@{}}
NLBM & LBM \\ \midrule
\multicolumn{2}{c}{\footnotesize $50 \times 20$} \\
0.95 & 0.97 \\
(0.13) & (0.17) \\
\multicolumn{2}{c}{\footnotesize $50 \times 50$} \\
0.99 & 1.00 \\
(0.05) & (0.03) \\
\multicolumn{2}{c}{\footnotesize $100 \times 100$} \\
1.00 & 1.00 \\
(0.01) & (0.01) \\
\end{tabular} & \begin{tabular}[t]{@{}l@{}}\textbf{S4} \\[-4pt] \makebox[0.2667\textwidth][r]{\includegraphics[width=0.2667\textwidth, height=5cm]{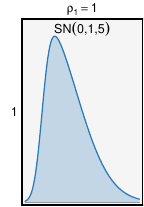}}\end{tabular} & \begin{tabular}[t]{@{}cc@{}}
NLBM & LBM \\ \midrule
\multicolumn{2}{c}{\footnotesize $50 \times 20$} \\
0.96 & 0.72 \\
(0.20) & (0.45) \\
\multicolumn{2}{c}{\footnotesize $50 \times 50$} \\
0.92 & 0.62 \\
(0.27) & (0.49) \\
\multicolumn{2}{c}{\footnotesize $100 \times 100$} \\
0.96 & 0.08 \\
(0.20) & (0.27) \\
\end{tabular} \\
\bottomrule
\end{tabular*}
\caption{Each panel represents the data matrix divided into blocks and reports, in each block, the generating distribution and its density, together with the row and column group proportions. Here, $\mathrm{SN}(\xi, \omega, \alpha)$ denotes the skew-normal distribution with location $\xi$, scale $\omega$ and shape $\alpha$, and $t_\nu$ denotes Student's $t$ distribution with $\nu$ degrees of freedom. At the right of each data matrix, mean CARI (standard deviation) over 100 simulations, for each matrix size $n \times p$.
}\label{tab:simulazioni}
\end{table}

Table~\ref{tab:simulazioni} reports the mean and standard deviation of the CARI over the 100 replications.
Overall, NLBM recovers the block structure adequately in all scenarios, with an accuracy that is stable or improves as the matrix grows. 
 None of the features varied in the scenarios proves critical: unbalanced group proportions and heterogeneous block variances do not hamper the recovery of the structure, and small groups are detected as well as larger ones (S1). Skewness and heavy tails in the block densities leave the result essentially unaffected, showing that what matters for the procedure is the location of the modes rather than the shape of the densities (S2). Groups that cannot be seen in the marginal distribution of the rows and columns, and emerge only when rows and columns are considered jointly, are also identified accurately, even if modes are closely spaced (S3). When the data have no block structure, the procedure recognizes it and, with only a few exceptions, returns a single block, without creating spurious groups to accommodate an asymmetric distribution (S4). 

The comparison with the LBM shows that NLBM does not pay for its greater flexibility with a loss of accuracy. When the data are generated by a Gaussian latent block model, as in S1 and S3, NLBM is generally as accurate as the correctly specified parametric model, even when the blocks overlap strongly. In the latter case, the parametric model takes slight advantage of its additional assumption only on small matrices. However, even a correctly specified LBM is exposed to errors in the choice of the number of groups, which the ICL tends to overestimate slightly. Additionally, the LBM turns out to be less robust to departures from the model assumptions and the underlying concept of a group: when the blocks are skewed or heavy-tailed (S2, S4), it splits data into groups even when they are internally homogeneous. This weakness worsens as the size of the matrix increases, which is the opposite of NLBM's behavior. Larger matrices provide more evidence that the blocks are not Gaussian, and the model accommodates it by adding groups. More data, therefore, do not remedy a misspecified notion of group; they make its consequences more severe.

\subsection{Real data applications}
Beyond testing the procedure via simulations, we also present two real data applications, where it is harder to assess whether a pattern exists and how clearly it emerges. 

Originally synthesized via Google Earth Engine and sourced from Kaggle\footnote{kaggle.com/\!datasets/\!zanderventer/\!environmental-variables-for-world-countries}, the first considered dataset provides a characterization of global biophysical profiles. Each observation represents a national-level aggregation of geospatial data, where pixel-level information has been processed through zonal statistics at a spatial reduction scale of about 10 km. After removing 1 variable (wind speed) and 19 observations with missing values, the data include 26 continuous variables covering bioclimatic indicators (temperature and precipitation patterns, isothermality, and cloudiness), physiographic metrics (elevation, slope, and aspect), land cover composition (tree canopy and cropland percentages), and anthropogenic accessibility (travel time to urban centers) across 224 countries. Four skewed variables (accessibility, elevation, and dry-season precipitation indicators) have been log-transformed, and all variables  standardized.

We have applied NLBM with the same specification as in the simulations, i.e. starting from an overestimate of both $K$ and $L$ equal to 10, and with a BIC-type penalty in the selection of the bandwidths. As for the LBM, the model degenerates for some $K$ and $L$ when block-specific variances are allowed; hence,  unlike in the simulations, we consider a model with equal variances across blocks. The numbers of groups are here again selected by ICL, over $K = 1, \dots, 16$ and $L = 1, \dots, 12$.

\begin{figure}[t]
  \hspace*{-0.5cm}\includegraphics[scale=.5]{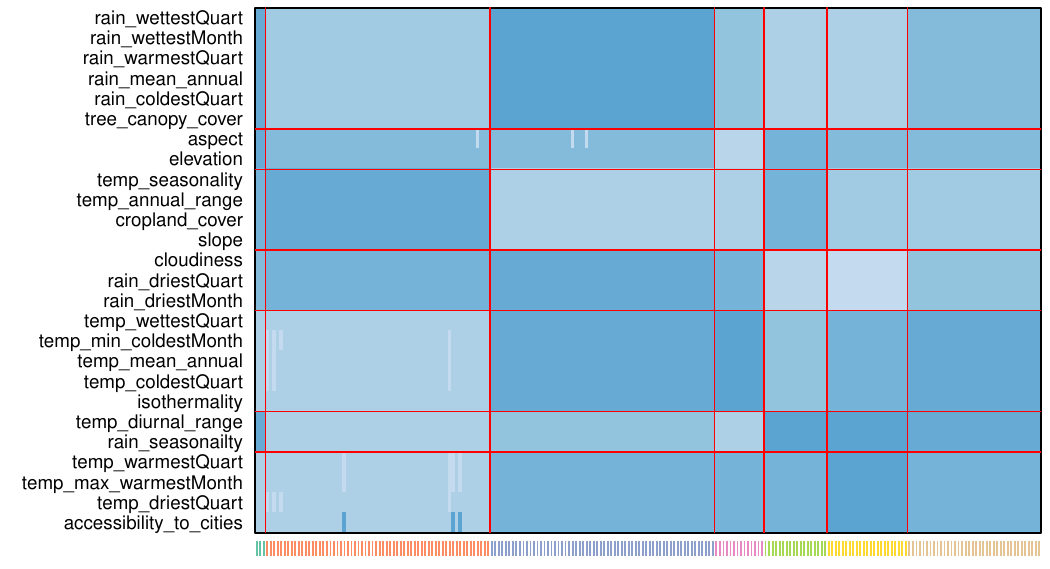}
  \hspace*{-0.4cm}\includegraphics[width=.55\textwidth, height=5cm]{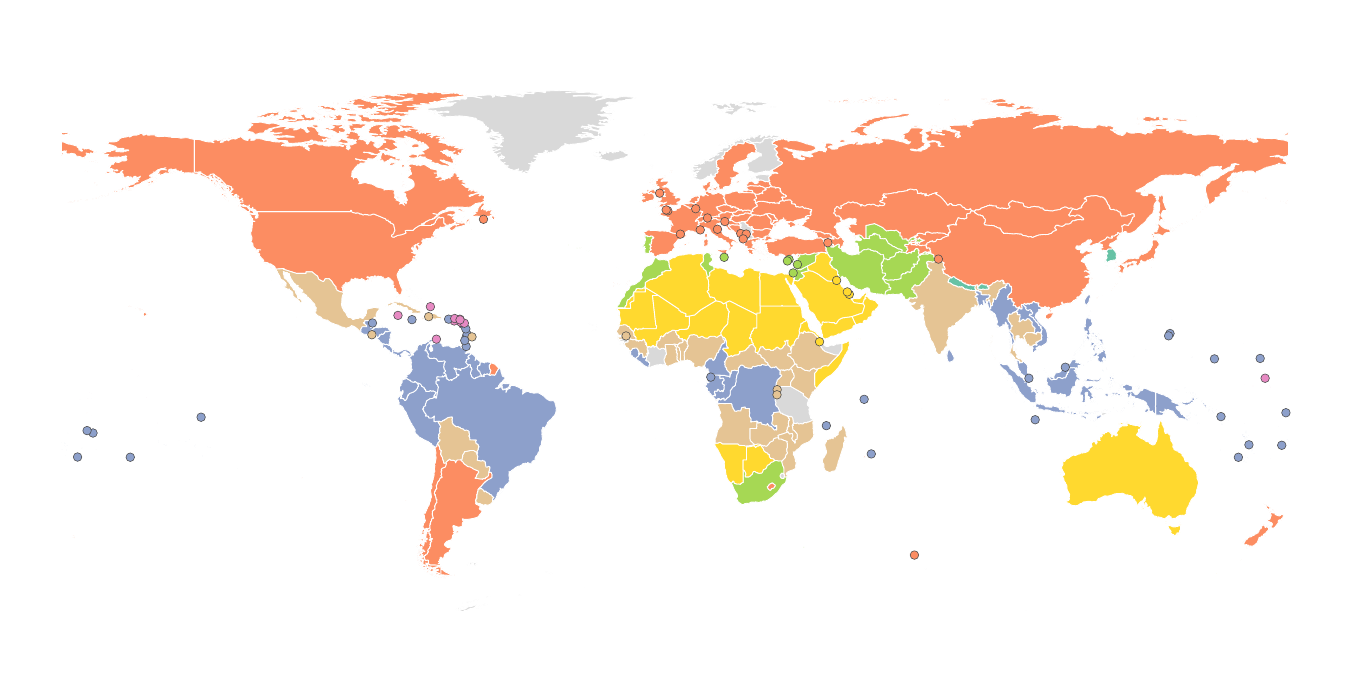}\\
  \hspace*{-0.5cm}\includegraphics[scale=.5]{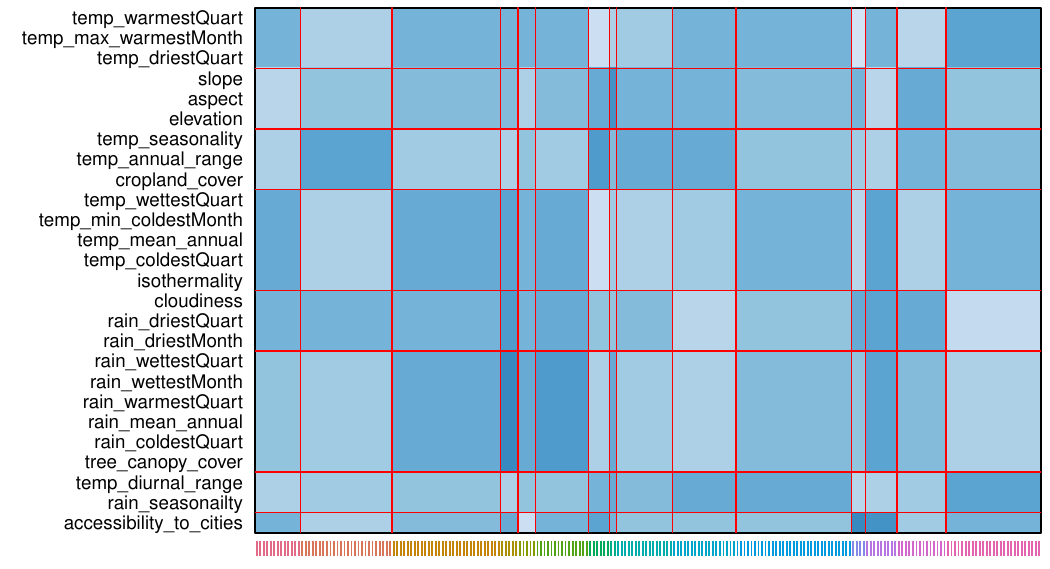}
  \hspace*{-0.4cm}\includegraphics[width=.5\textwidth, height=5cm]{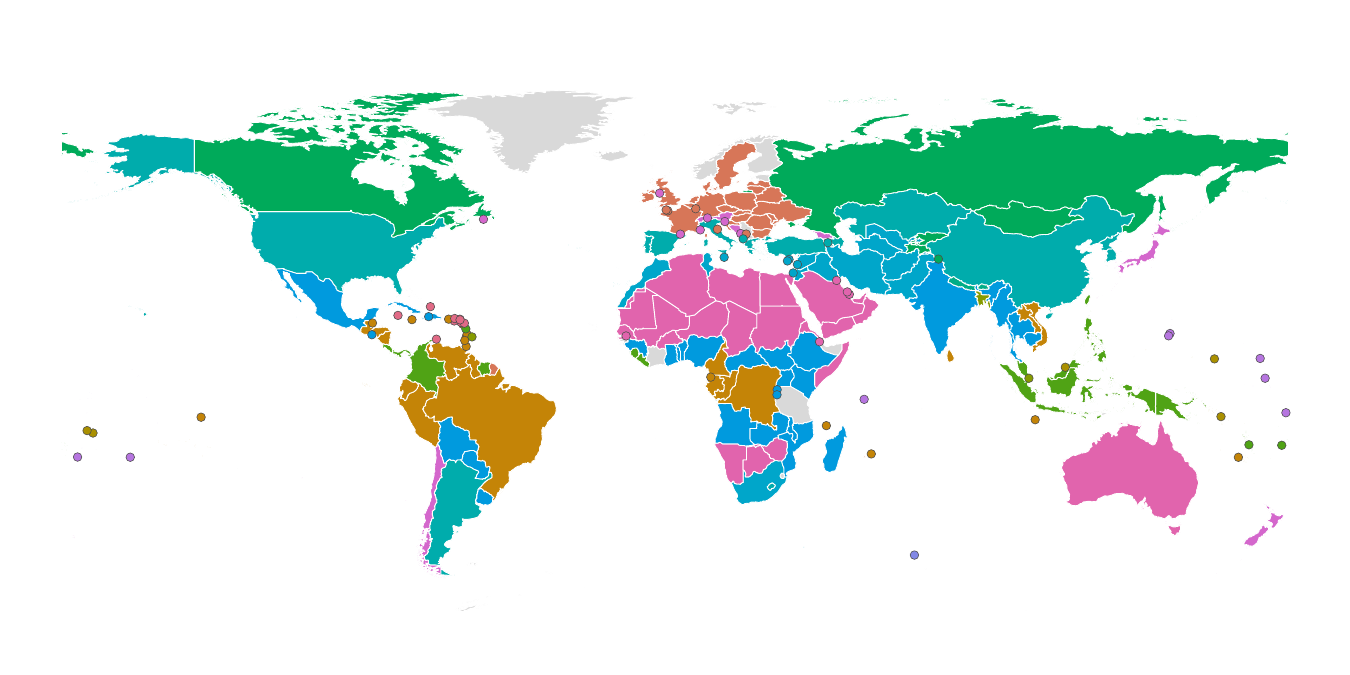}
  \caption{Results of NLBM (top row) and LBM (bottom row) on the Google Earth Engine data: on the left panel, rows and columns of the transposed matrix have been rearranged into the estimated blocks; each cell is coloured with an intensity that increases with the mode (NLBM) or the mean (LBM) of its block; on the right, map of the row clusters, with countries assigned to the same block associated with the same colour.}
  \label{fig:countries}
\end{figure}

Figure~\ref{fig:countries} shows the results. 
The NLBM identifies 7 column clusters and 7 row clusters, claiming a sensible interpretation. The column clusters separate the main dimensions of the environmental profile: temperature levels, thermal variability, amount and seasonality of precipitation, and topography, with land cover variables joining the climatic indicators they are most related to. The row clusters, shown on the map on the right of the figure, essentially reproduce the major climatic zones of the world, nested around the equator: the humid tropics along the equatorial belt are followed, moving towards the poles in both hemispheres, by the seasonally dry tropics, the hot deserts and the Mediterranean and semi-arid belt, and finally by the temperate and cold regions. Two further groups collect small low-lying islands and a very small residual group. The matrix of modes also flags a few outlying cells, which appear in the figure  with a colour different from that of their block. They correspond to the extreme winter and mean annual temperatures of cold countries like Russia and Canada, the cold summers and limited accessibility of the sub-Antarctic islands, and the aspect of three very small territories (San Marino, the Marshall Islands and Tuvalu), for which the variable is averaged over a tiny area.
The LBM selects 8 column clusters and 15 row clusters, which essentially reproduce the partitions obtained by NLBM in a more fragmented form, with several row clusters including only a handful of countries.

\begin{figure}[t]
  \hspace*{-0.5cm}\includegraphics[scale=.5]{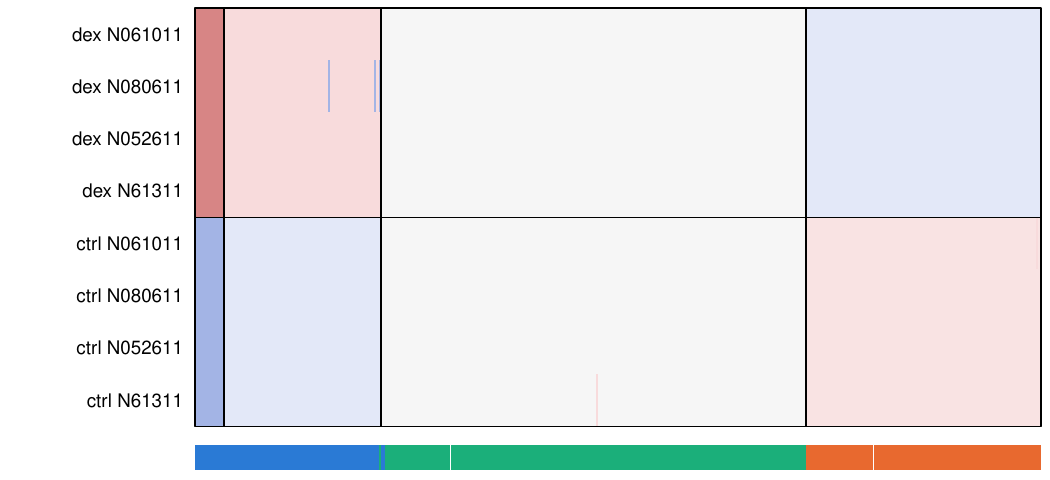}
  \includegraphics[scale=.5]{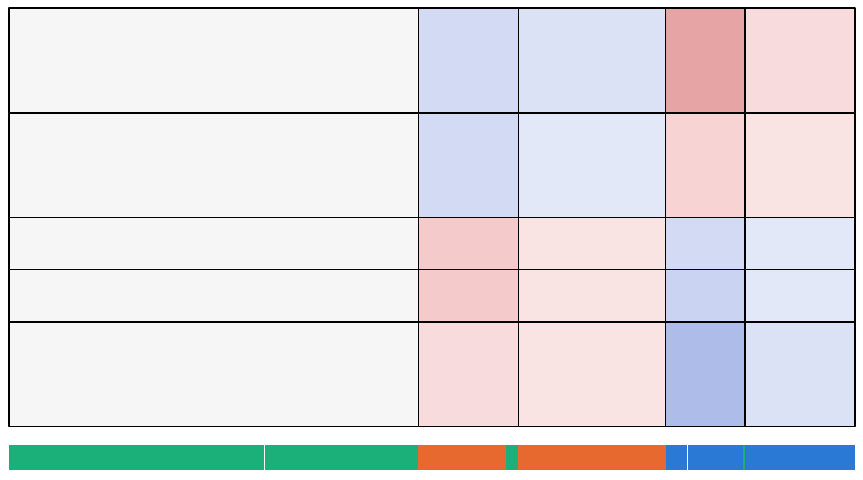}
  \caption{Airway data: rows and columns of the transposed matrix have been rearranged into the
estimated blocks; each cell is coloured with an intensity that increases with the mode (NLBM, left)
or the mean (LBM, right) of its block; in both panels the treated samples are in the upper half and the controls in the lower half. The strip below each matrix marks the genes selected as DE, more expressed in the controls (orange) or in the treated samples (blue), and as non-DE (green), according to the adjusted $p$-values.}
  \label{fig:airway}
\end{figure}

The second example refers to the airway data \citep{Himes2014}, describing RNA-seq measurements of 63677 genes in airway smooth muscle cells: four primary cell lines were cultured both with and without dexamethasone, a synthetic glucocorticoid, yielding four treated and four control samples paired by cell line.
After removing lowly expressed genes \citep{Chen2016}, 14224 genes are retained. Following \citet{Law2014}, a linear model with treatment and cell line as covariates is fitted to the log-counts of each gene, yielding an adjusted $p$-value for the difference between treated and control samples. To enhance a signal that is necessarily diluted among a large number of genes, and to reduce the computational burden, we label as differentially expressed (DE) the 1000 genes with the smallest adjusted $p$-values and as non-DE the 1000 genes with the largest ones, and we randomly select 250 genes from each group. We then normalize the log-counts for sequencing depth and center them on the mean of each gene, so that only the variation across samples is retained. Both NLBM and LBM are applied to the resulting $500 \times 8$ matrix. The initialization is the same as in the previous examples, except for the sample clusters, initialized at $L_0 = 4$ since there are only eight samples. The results are reported in Figure~\ref{fig:airway}.

NLBM identifies 4 gene clusters and 2 sample clusters. The sample clusters coincide exactly with the treated and control samples, and each of them includes one sample per cell line, so the differences between donors do not give rise to clusters. The gene clusters separate DE and non-DE genes almost perfectly. The non-DE genes form a single cluster, whose mode is zero in both sample clusters. The DE genes are split according to the direction of the effect into genes more expressed in the controls and genes more expressed in the treated samples; the latter are further split into a small cluster of genes with a strong effect and a larger one with a moderate effect. Here again, a few cells converging to a mode different from the main mode of the blocks are flagged as outliers. 
The LBM, with the number of clusters selected by ICL, yields 5 gene clusters and 5 sample clusters. Treated and control samples are still never mixed, but each of the two groups is further split according to the cell line, so that the differences between donors give rise to clusters. The DE genes are split into two clusters for each direction of the effect, and a few non-DE genes are assigned to a cluster of DE genes.

\section{Final remarks}\label{sec:concl}
In this paper we have extended modal clustering to the co-clustering framework by introducing the NLBM, which relaxes the parametric block homogeneity assumption of the LBM into the weaker requirement of block unimodality. The ME2M algorithm determines the row and column partitions while simultaneously estimating the block densities. We have shown that it converges to a stationary point, from which the modal partition is read off, and that the resulting bandwidths are optimal for the final partition. Both simulations and real-data applications have shown that the method is flexible and robust to blocks with skewed, heavy-tailed or heterogeneous distributions, and the number of row and column clusters, automatically determined, is accurate. NLBM therefore offers a natural alternative to the classical LBM, which has proved less robust whenever the block distributions depart from the parametric assumptions.

The modal notion of cluster also sets the limits of the method. Blocks are identified by their modes, so groups that differ only in scale, and not in location, cannot be detected as long as they share the same mode, regardless of their dispersion. Hence, when blocks of cells are believed to differ only in variance, the LBM is to be preferred.

Because the penalty in the bandwidth selection encourages block unimodality without enforcing it, a block density may still remain multimodal; when this happens, the cells attracted to a secondary mode are flagged as outliers. The suggested rule of thumb for the penalty weight works adequately, and further unreported analyses indicate that stronger penalties yield progressively coarser, nested partitions, so that the weight effectively acts as a resolution parameter. A more systematic study of this behaviour is anyway left for future work.

Finally, the flexibility of NLBM comes at a computational cost. Each iteration requires kernel density estimates within every block, and fitting NLBM is considerably slower than fitting the LBM over the whole grid of $(K, L)$ values, especially on large matrices. 

\appendix
\section{Proofs}
\label{app:proofs}

\begin{proof}[Proof of Proposition~\ref{prop:ascent}]
By Jensen inequality, for any distribution $q(\mathbf{z},\mathbf{w})$ 
\begin{align*}
\log\hat f_{\mycallib{X}}(\mycallib{x}^{(t)})=&\log\sum_{(\mathbf{z},\mathbf{w})}q(\mathbf{z},\mathbf{w})\,\frac{\prod_{i,k}\pi_k^{z_{ik}}\prod_{j,\ell}\rho_\ell^{w_{j\ell}}\prod_{i,j,k,\ell}\hat f_{k\ell}(x^{(t)}_{ij})^{z_{ik}w_{j\ell}}}{q(\mathbf{z},\mathbf{w})}\\
\ge&  \sum_{(\mathbf{z},\mathbf{w})}q(\mathbf{z},\mathbf{w})\log\frac{\prod_{i,k}\pi_k^{z_{ik}}\prod_{j,\ell}\rho_\ell^{w_{j\ell}}\prod_{i,j,k,\ell}\hat f_{k\ell}(x^{(t)}_{ij})^{z_{ik}w_{j\ell}}}{q(\mathbf{z},\mathbf{w})}\\
=& \mathbb{E}_q\Big[\sum_{i,k}z_{ik}\log\pi_k+\sum_{j,\ell}w_{j\ell}\log\rho_\ell+\sum_{i,j,k,\ell}z_{ik}w_{j\ell}\log\hat f_{k\ell}(x^{(t)}_{ij})-\log q(\mathbf{z},\mathbf{w})\Big].
\end{align*}
Let now
$q(\mathbf{z},\mathbf{w})=\prod_{i,k}\tau_{ik}^{z_{ik}}\prod_{j,\ell}\gamma_{j\ell}^{w_{j\ell}}$,
under which the rows and the columns are independent, so that
\begin{equation*}
\mathbb{E}_q(z_{ik})=\tau_{ik},\qquad \mathbb{E}_q(w_{j\ell})=\gamma_{j\ell},\qquad \mathbb{E}_q(z_{ik}w_{j\ell})=\tau_{ik}\gamma_{j\ell}.
\end{equation*}
The right-hand side above is then
\begin{equation*}
\sum_{i,k}\tau_{ik}\log\pi_k+\sum_{j,\ell}\gamma_{j\ell}\log\rho_\ell+\sum_{i,j,k,\ell}\tau_{ik}\gamma_{j\ell}\log\hat f_{k\ell}(x^{(t)}_{ij})-\sum_{i,k}\tau_{ik}\log\tau_{ik}-\sum_{j,\ell}\gamma_{j\ell}\log\gamma_{j\ell} =\mathcal F(\boldsymbol{\tau},\boldsymbol{\gamma};\mycallib{x}^{(t)}).
\end{equation*}
By definition,
\begin{equation*}
\mathcal F(\boldsymbol{\tau}^{(t-1)},\boldsymbol{\gamma}^{(t-1)};\mycallib{x}^{(t)})=C+\sum_{i,j, k,\ell}\tau^{(t-1)}_{ik}\gamma^{(t-1)}_{j\ell}\log\hat f_{k\ell}(x^{(t)}_{ij}),
\end{equation*}
where $C$ does not depend on $\mycallib{x}^{(t)}$. To show that $\mathcal F(\boldsymbol{\tau}^{(t-1)},\boldsymbol{\gamma}^{(t-1)};\mycallib{x}^{(t-1)})\le\mathcal F(\boldsymbol{\tau}^{(t-1)},\boldsymbol{\gamma}^{(t-1)};\mycallib{x}^{(t)})$, we then just need to show that, for each cell, the sum over $(k,\ell)$ does not decrease when $x^{(t-1)}_{ij}$ is replaced by $x^{(t)}_{ij}$. 
For a given $u,$ $x_{ij}$ and block $(k,\ell),$ consider now the ratio 
\begin{align*}
\frac{\hat f_{k\ell}(u)}{\hat f_{k\ell}(x^{(t-1)}_{ij})}=&\sum_{i',j'}\frac{\tilde z_{i'k}\tilde w_{j'\ell}\,K_{h_{k\ell}}(u-x_{i'j'})}{n_{k}p_\ell\,\hat f_{k\ell}(x^{(t-1)}_{ij})} \\
=& \sum_{i',j'}\frac{\tilde z_{i'k}\tilde w_{j'\ell}\,K_{h_{k\ell}}(x^{(t-1)}_{ij}-x_{i'j'})}{n_{k}p_\ell\,\hat f_{k\ell}(x^{(t-1)}_{ij})}\cdot\frac{K_{h_{k\ell}}(u-x_{i'j'})}{K_{h_{k\ell}}(x^{(t-1)}_{ij}-x_{i'j'})}\\
=& \sum_{i',j'}\alpha_{i'j'}(x^{(t-1)}_{ij})\frac{K_{h_{k\ell}}(u-x_{i'j'})}{K_{h_{k\ell}}(x^{(t-1)}_{ij}-x_{i'j'})},
\end{align*}
where $\sum_{i',j'}\alpha_{i'j'}(x^{(t-1)}_{ij})=1$ and $M_{k\ell}(x^{(t-1)}_{ij})=\sum_{i',j'}\alpha_{i'j'}(x^{(t-1)}_{ij})x_{i'j'}$. 
 By Jensen inequality and since $K_h$ is the $N(0,h^2)$ density, it then follows that 
\begin{align*}
\log\frac{\hat f_{k\ell}(u)}{\hat f_{k\ell}(x^{(t-1)}_{ij})}\ge&\ \sum_{i',j'} \alpha_{i'j'}(x^{(t-1)}_{ij}) \log \frac{K_{h_{k\ell}}(u-x_{i'j'})}{K_{h_{k\ell}}(x^{(t-1)}_{ij}-x_{i'j'})}\\
=&\sum_{i',j'}\alpha_{i'j'}(x^{(t-1)}_{ij})\frac{(x^{(t-1)}_{ij}-x_{i'j'})^2-(u-x_{i'j'})^2}{2h_{k\ell}^2}\\
=&\sum_{i',j'}\alpha_{i'j'}(x^{(t-1)}_{ij})\frac{(x^{(t-1)}_{ij}-u)(x^{(t-1)}_{ij}+u-2x_{i'j'})}{2h_{k\ell}^2}\\
=&\frac{(x^{(t-1)}_{ij}-u)\big(x^{(t-1)}_{ij}+u-2M_{k\ell}(x^{(t-1)}_{ij})\big)}{2h_{k\ell}^2}\\
=&\frac{\big(x^{(t-1)}_{ij}-M_{k\ell}(x^{(t-1)}_{ij})\big)^2-\big(u-M_{k\ell}(x^{(t-1)}_{ij})\big)^2}{2h_{k\ell}^2}.
\end{align*}

Since this holds for every block, multiplying by
$\tau^{(t-1)}_{ik}\gamma^{(t-1)}_{j\ell}$ and summing over $(k,\ell)$ gives
\begin{equation*}
\sum_{k,\ell}\tau^{(t-1)}_{ik}\gamma^{(t-1)}_{j\ell}\log\frac{\hat f_{k\ell}(u)}{\hat f_{k\ell}(x^{(t-1)}_{ij})}\ \ge\ \sum_{k,\ell}\tau^{(t-1)}_{ik}\gamma^{(t-1)}_{j\ell}\,\frac{\big(x^{(t-1)}_{ij}-M_{k\ell}(x^{(t-1)}_{ij})\big)^2-\big(u-M_{k\ell}(x^{(t-1)}_{ij})\big)^2}{2h_{k\ell}^2}.
\end{equation*}
Since the weights $\tau^{(t-1)}_{ik}\gamma^{(t-1)}_{j\ell}$ are nonnegative and
sum to one, the right-hand side is a strictly concave quadratic function of $u$,
which vanishes at $u=x^{(t-1)}_{ij}$ and is maximized where its derivative
$\sum_{k,\ell}\tau^{(t-1)}_{ik}\gamma^{(t-1)}_{j\ell}h_{k\ell}^{-2}\big(M_{k\ell}(x^{(t-1)}_{ij})-u\big)$
vanishes, that is, at $u=x^{(t)}_{ij}$ by \eqref{eq:M2step}. Its value at
$u=x^{(t)}_{ij}$ is therefore nonnegative, and positive unless
$x^{(t)}_{ij}=x^{(t-1)}_{ij}$. Hence
\begin{equation*}
\sum_{k,\ell}\tau^{(t-1)}_{ik}\gamma^{(t-1)}_{j\ell}\log\hat f_{k\ell}(x^{(t)}_{ij})\ \ge\ \sum_{k,\ell}\tau^{(t-1)}_{ik}\gamma^{(t-1)}_{j\ell}\log\hat f_{k\ell}(x^{(t-1)}_{ij}),
\end{equation*}
with strict inequality unless $x^{(t)}_{ij}=x^{(t-1)}_{ij}$. Hence
$\mathcal F(\boldsymbol{\tau}^{(t-1)},\boldsymbol{\gamma}^{(t-1)};\mycallib{x}^{(t-1)})\le\mathcal F(\boldsymbol{\tau}^{(t-1)},\boldsymbol{\gamma}^{(t-1)};\mycallib{x}^{(t)})$,
with strict inequality unless $\mycallib{x}^{(t)}=\mycallib{x}^{(t-1)}$.

We now show the second inequality, in which only $\boldsymbol{\tau}$ changes. By definition,
\begin{equation}
\mathcal F(\boldsymbol{\tau},\boldsymbol{\gamma}^{(t-1)};\mycallib{x}^{(t)})=C+\sum_{i}\sum_{k}\tau_{ik}\Big[\log\pi_k+\sum_{j,\ell}\gamma^{(t-1)}_{j\ell}\log\hat f_{k\ell}(x^{(t)}_{ij})-\log\tau_{ik}\Big],
\label{eq:innersum_tau}
\end{equation}
where $C$ does not depend on $\boldsymbol{\tau}$. Each inner sum in \eqref{eq:innersum_tau} depends only on the $i$-th row of $\boldsymbol{\tau}$, so we just need to show that, for each row, it is maximized by $\tau^{(t)}_{ik}$. Making the normalizing constant explicit in the first equation in \eqref{eq:estep}  we have
$$\tau_{ik}^{(t)}= \frac{\pi_k\exp\Big(\sum_{j,\ell}\gamma_{j\ell}^{(t-1)}\log\hat f_{k\ell}\big(x_{ij}^{(t)}\big)\Big)}{\sum_{k'}\pi_{k'}\exp\Big(\sum_{j,\ell}\gamma_{j\ell}^{(t-1)}\log\hat f_{k'\ell}\big(x_{ij}^{(t)}\big)\Big)},$$
and taking logarithms gives, for every $k$,
\begin{equation*}
\log\pi_k+\sum_{j,\ell}\gamma^{(t-1)}_{j\ell}\log\hat f_{k\ell}(x^{(t)}_{ij})=\log\tau^{(t)}_{ik}+\log\sum_{k'}\pi_{k'}\exp\Big(\sum_{j,\ell}\gamma^{(t-1)}_{j\ell}\log\hat f_{k'\ell}(x^{(t)}_{ij})\Big).
\end{equation*}
Hence the inner sum in \eqref{eq:innersum_tau} becomes
\begin{equation*}
\log\sum_{k'}\pi_{k'}\exp\Big(\sum_{j,\ell}\gamma^{(t-1)}_{j\ell}\log\hat f_{k'\ell}(x^{(t)}_{ij})\Big)+\sum_k\tau_{ik}\log\frac{\tau^{(t)}_{ik}}{\tau_{ik}},
\end{equation*}
since $\sum_k\tau_{ik}=1$. By Jensen inequality, the second term satisfies
\begin{equation*}
\sum_k\tau_{ik}\log\frac{\tau^{(t)}_{ik}}{\tau_{ik}}\le\log\sum_{k:\,\tau_{ik}>0}\tau^{(t)}_{ik}\le 0,
\end{equation*}
with equality only when $\tau_{ik}=\tau^{(t)}_{ik}$ for every $k$.
Indeed, since the logarithm is strictly concave, the first inequality holds with equality
only if the ratio $\tau^{(t)}_{ik}/\tau_{ik}$ takes a common value $c$ for all $k$ such that
$\tau_{ik}>0$. Since $\tau^{(t)}_{ik}>0$ for every $k$, the second holds with equality only
if $\tau_{ik}>0$ for every $k$. Together, the two conditions give
$\tau^{(t)}_{ik}=c\,\tau_{ik}$ for every $k$, and summing over $k$ yields $c=1$.
As the first term does not depend on $\boldsymbol{\tau}$, it follows that
$\mathcal F(\boldsymbol{\tau}^{(t-1)},\boldsymbol{\gamma}^{(t-1)};\mycallib{x}^{(t)})\le\mathcal F(\boldsymbol{\tau}^{(t)},\boldsymbol{\gamma}^{(t-1)};\mycallib{x}^{(t)})$, with equality only when $\boldsymbol\tau^{(t-1)}=\boldsymbol\tau^{(t)}$.

The third inequality follows by the same argument, exchanging the roles of rows and columns, for $\boldsymbol{\tau}=\boldsymbol{\tau}^{(t)}$ fixed and $\boldsymbol{\gamma}^{(t)}$ given by the second equation in \eqref{eq:estep}.

Throughout the proof, we adopt the convention $0\log 0=0$, so as to allow for null entries of $\boldsymbol{\tau}$ and $\boldsymbol{\gamma}$, as when a group is being emptied.\end{proof}

\begin{proof}[Proof of Proposition~\ref{prop:convergence}]

For $t> T$, $\hat f_{\mycallib{X}}$ is estimated on the same partitions $(\tilde{\mathbf z},\tilde{\mathbf w})$ and stays fixed. Results (i) and (ii) follow from the Global Convergence Theorem of \citet{zangwill_69}, as stated by \citet{Wu1983}: given a solution set $\Gamma$, if the sequence lies in a compact set, the update is continuous, and a continuous
function never decreases along the sequence and increases strictly at every point
outside $\Gamma$, then every limit point of the sequence lies in $\Gamma$ and the
function converges monotonically. We take as $\Gamma$ the set of stationary points 
of $\tilde {\mathcal F}$, and only need to show that these conditions hold for the function $\tilde {\mathcal F}$ and
the sequence of positions and membership probabilities produced by \eqref{eq:M2step} and \eqref{eq:estep}. 

By \eqref{eq:M2step}, each position is a weighted average of the $M_{k\ell}(\cdot)$, which are in turn weighted averages of the $x_{ij}$, so positions stay within the range of the data. Membership probabilities lie in $[0,1]$. The sequence therefore lies in a product of closed and bounded intervals, which is compact.

Being built from positive Gaussian kernels through sums, ratios, logarithms and exponentials, both the  update map defined by \eqref{eq:M2step}, \eqref{eq:estep} and the objective $\tilde{\mathcal F}$ are continuous in the positions and membership probabilities. 

By Proposition~\ref{prop:ascent}, $\tilde{\mathcal F}$ never decreases along the sequence, and increases strictly unless positions and membership probabilities are unchanged. To verify the last condition, it therefore remains to show that a point left unchanged is stationary. Unchanged membership probabilities already maximize $\tilde{\mathcal F}$, since \eqref{eq:estep} does, as shown in the proof of Proposition~\ref{prop:ascent}. As for the positions, since $M_{k\ell}$ is a mean-shift step on $\hat f_{k\ell}$, $M_{k\ell}(x)-x=h_{k\ell}^2\hat f'_{k\ell}(x)/\hat f_{k\ell}(x)$ \citep{CarreiraPerpinan2007}, hence a position left unchanged by \eqref{eq:M2step} satisfies
$$\frac{\partial\tilde{\mathcal F}}{\partial x_{ij}}=\sum_{k,\ell}\tau_{ik}\gamma_{j\ell}\,\frac{\hat f'_{k\ell}(x_{ij})}{\hat f_{k\ell}(x_{ij})}=\sum_{k,\ell}\tau_{ik}\gamma_{j\ell}h_{k\ell}^{-2}\bigl(M_{k\ell}(x_{ij})-x_{ij}\bigr)=0.$$
Finally, for $t\ge T$, $\tilde z_{ik}=1$ implies $\tau^{(t)}_{ik}\ge\tau^{(t)}_{ik'}$ for all $k'$. This weak inequality is preserved along a subsequence converging to $\boldsymbol\tau^{*}$, so $\tau^{*}_{ik}=\max_{k'}\tau^{*}_{ik'}$. The same argument applies to the columns.

\end{proof}

\section*{Acknowledgments}
The authors wish to thank Alessandro Casa with whom the first idea of this work was conceived, for stimulating early discussions.

Preliminary results of this paper were presented at the Joint Meeting SIS–FENStatS (2026).

This publication was produced with funding from the Italian Ministry of University and Research under the Call for Proposals
related to the scrolling of the final rankings of the PRIN 2022 call,
Project N. 20224CRB9E, CUP C53C24000730006
Grant Assignment Decree No. 1401 adopted on 18.9.2024 by MUR.

\section*{Declaration of generative AI and AI-assisted technologies}

During the preparation of this manuscript, the authors used Anthropic’s Claude Opus 5.5 for proofreading, grammatical correction, and general consistency checks. Following the use of this tool, the authors reviewed and edited the content and take full responsibility for the accuracy and integrity of the publication.

\bibliographystyle{plainnat} 
\bibliography{biblio}
\end{document}